\documentclass[reprint,amsmath,amssymb,aps,nofootinbib]{revtex4-2}
\usepackage{graphicx}
\usepackage{hyperref}
\usepackage{amsmath,amssymb,amsthm,bm}
\usepackage{booktabs}
\usepackage{xcolor}
\usepackage{comment}

\newcommand{\sD}{\mathfrak{D}}
\newcommand{\K}{\mathcal{K}}
\newcommand{\dd}{\mathrm{d}}

\newcommand{\JE}{J_{\mathcal E}}
\newcommand{\JPsi}{J_{\Psi}}

\newcommand{\threej}[6]{\begin{pmatrix}#1&#2&#3\\#4&#5&#6\end{pmatrix}}

\newcommand{\orcid}[1]{\href{https://orcid.org/#1}{\includegraphics[width=8pt]{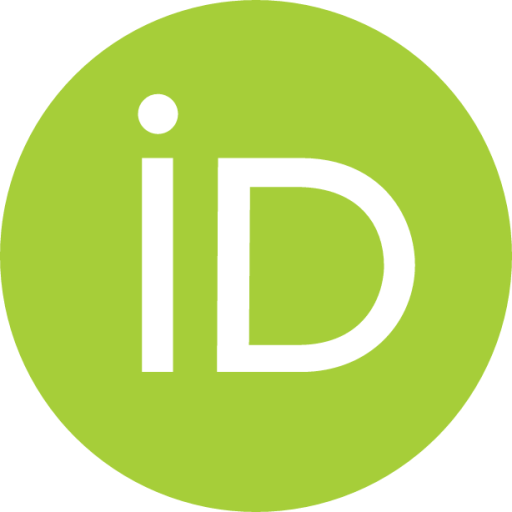}}}

\begin{document}
\title{Beyond gravitational memory: observable impact of oscillatory null radiation}

\author{Jann Zosso \orcid{0000-0002-2671-7531}}
\email{jann.zosso@uzh.ch}
\affiliation{Physik-Institut, University of Z\"urich, Winterthurerstrasse 190, 8057 Z\"urich, Switzerland}
\affiliation{Center of Gravity, Niels Bohr Institute, Blegdamsvej 17, 2100 Copenhagen, Denmark}
\author{David Maibach \orcid{0000-0002-5294-464X}}
\email{david.maibach@kuleuven.be}
\affiliation{Institute for Theoretical Physics, University of Heidelberg, Philosophenweg 16,
D-69120	Heidelberg,
Germany} 
\affiliation{Institute for Theoretical Physics, KU Leuven, Celestijnenlaan 200D, B-3001 Leuven, Belgium}
\date{\today}

\begin{abstract}
The asymptotic Bondi–Metzner–Sachs balance laws identify a nonlinear contribution to gravitational radiation sourced by the instantaneous null energy flux. This contribution contains more than the familiar nonlinear displacement-memory rise. Using massive black hole binaries observable with LISA as an example, we show that the oscillatory null radiation attains signal-to-noise ratios comparable to or greater than those of displacement memory across a broad region of the parameter space. We therefore argue that waveform models targeting gravitational memory must account for the complete nonlinear null radiation. At the same time, a claim of memory detection requires distinguishing the memory rise from its oscillatory null counterpart. Using a Fisher projection, we provide further evidence that, despite their common physical origin, the two contributions generally constitute distinguishable observational signatures. Our results thus open complementary prospects for probing the nonlinear nature of gravitational radiation beyond gravitational memory.
\end{abstract}
\maketitle

\section{Introduction}\label{sec:intro}

A fundamental manifestation of the nonlinearity of general relativity (GR) is that the energy carried away by gravitational waves (GWs) itself sources additional gravitational radiation. Perhaps the most prominent consequence of this self-interaction is nonlinear gravitational memory~\cite{Christodoulou:1991cr,PhysRevD.44.R2945,Blanchet:1992br,Thorne:1992sdb,Favata:2009ii,Bieri:2013ada,Garfinkle:2022dnm}, which manifests itself as a permanent displacement of freely falling test masses after the passage of a burst of gravitational radiation.

The existence of gravitational memory is intimately related to the asymptotic Bondi--Metzner--Sachs (BMS) symmetries of spacetime and the infrared structure of gravity~\cite{Bondi:1962px,Sachs:1962wk,Weinberg_PhysRev.140.B516,Strominger:2014pwa}. In particular, the associated BMS balance laws~\cite{Ashtekar:1981,Wald:1999wa,Ashtekar:2014zsa,Flanagan:2015pxa,Compere:2019gft,Ashtekar:2019viz,Mitman:2020bjf,DAmbrosio:2022clk,Mitman:2024uss,DAmbrosio:2024zok,Zosso:2026czc} provide exact constraints on the full asymptotic waveform, identifying a distinguished \emph{null} contribution $\JE$ sourced by the radiative energy flux and a complementary \emph{ordinary} contribution $\JPsi$ associated with the asymptotic charges. In the absence of matter emission, the former accounts for the complete nonlinear memory offset, which generally dominates the total memory from compact binary coalescences.

Crucially, however, the null radiation $\JE$ contains more than gravitational memory~\cite{Favata:2008yd,Ebersold:2019kdc,Blanchet:2023pce,Talbot:2018sgr,Mitman:2020bjf,Placidi:2023ofj,Gamboa_2025,Gasparotto:2023fcg,Zosso:2026czc}. In a spin-weighted spherical-harmonic (SWSH) decomposition of the strain from quasi-circular, nonprecessing binaries, the memory buildup is predominantly encoded in the $(\ell,m)=(2,0)$ mode of $\JE$, whereas its nonaxisymmetric $m\neq0$ modes are largely oscillatory. Efforts to incorporate null radiation into waveform models across merger have typically focused on its $(2,0)$ mode associated with gravitational memory, while the oscillatory null contributions have received little attention due to their comparatively small strain amplitudes~\cite{Rossello-Sastre:2024zlr,Albanesi:2024fts,Rossello-Sastre:2025dep,Elhashash:2025hqi,Elhashash:2026vro,Inchauspe:2024ibs,Cogez:2026frh}. Conversely, other studies employ the total null-flux contribution as a proxy for the time-dependent memory signal~\cite{Talbot:2018sgr,Grant:2022bla,Gasparotto:2023fcg,Cheung:2024zow,Mitman:2026zfg}.

With the detection of gravitational memory coming within reach through the combination of current GW observations~\cite{Lasky:2016knh,Hubner:2019sly,Hubner:2021amk,Grant:2022bla,Cheung:2024zow,Mitman:2026zfg}, and in particular through individual high-SNR events observable with next-generation detectors~\cite{Grant:2022bla,Goncharov:2023woe,Inchauspe:2024ibs,Cogez:2026frh}, we argue that neither neglecting the oscillatory null radiation in waveform modelling nor identifying the entire null contribution with the observable memory signal is generally justified. 

As already noted by one of us in Ref.~\cite{Zosso:2026czc}, the oscillatory null radiation may attain signal-to-noise ratios (SNRs) comparable to or greater than those of displacement memory. In this work, we establish this result across a broad region of the binary parameter space and show that, in the regime relevant to displacement-memory searches, the oscillatory null radiation can generally not be neglected. Using a local Fisher projection~\cite{Cutler:2007mi,Vallisneri:2012qq,Seymour:2026bjg}, we investigate its relevance both as a contribution to accurate waveform models and as a distinct observational signature of the nonlinear nature of gravitational radiation. At the same time, we demonstrate that the displacement-memory rise remains largely distinguishable from its oscillatory null counterpart. Since GW detectors are insensitive to the permanent strain offset itself, distinguishing the memory rise from other radiative contributions is essential for claiming a detection of gravitational memory. Our results therefore motivate two complementary observational objectives: the detection of gravitational displacement memory and the measurement of the full nonlinear null contribution entering the BMS balance laws.

\section{Nonlinear Null Radiation}\label{sec:theory}

\subsection{Displacement Memory and BMS Balance Laws}

The BMS balance laws of a localized gravitational radiation event within an asymptotically flat spacetime provide, at every asymptotic retarded time $u$ and radiation direction $\vec n(\theta,\phi)$, a constraint on the radiation strain scalar $h=h_+-ih_\times$ at leading order in $1/r$. In particular, they allow us to decompose the strain into a null and an ordinary contribution~\cite{Bieri:2013ada,Compere:2019gft,Mitman:2020bjf},
\begin{equation}
    h(u,\vec n)=\JE(u,\vec n)+\JPsi(u,\vec n)\,.
    \label{eq:bms}
\end{equation}
In the absence of matter emission and choosing a post-Newtonian Bondi frame\footnote{This includes the early-time conditions $\lim_{u\to-\infty}h(u)=0$ and $\lim_{u\to-\infty}\mathrm{Re}\,\Psi_2^0(u)=-M_{\rm ADM}$, the ADM mass \cite{Arnowitt:1962hi}.}, the two contributions are~\cite{Mitman:2020bjf,Mitman:2024uss,Zosso:2026czc}
\begin{align}
    \JE(u,\vec n)&=\frac{r}{4}\K\!\left[\int_{-\infty}^{u}\!\mathrm du'\,|\dot h(u',\vec n)|^2\right],\label{eq:JE}\\
    \JPsi(u,\vec n)&=-\frac1r\K\!\left[\Psi_2^0(u,\vec n)+\frac{r^2}{4}\dot h(u,\vec n)\bar h(u,\vec n)\right].\label{eq:JPsi}
\end{align}
Here $\Psi_2^0=\lim_{r\to\infty}r^3\Psi_2$ is the Coulombic asymptotic Weyl coefficient and $\K=\tfrac12\bar\eth^{\,2}\sD^{-1}$ is an angular operator defined in Appendix~\ref{app:proof} (see also Ref.~\cite{Zosso:2026czc} for a pedagogical introduction). Thus, $\JE$ is sourced by the energy flux of the GWs themselves, whereas the charge-related $\JPsi$ contains the primary radiation associated with the source motion. Importantly, for a given Bondi frame and initial value, the instantaneous GW energy flux uniquely determines the time evolution and mode content of $\JE$ and therefore singles out the null radiation without relying on a perturbative expansion (see also Appendix~\ref{app:proof}).\footnote{Note that this is not a decomposition into linear and nonlinear radiation, as $\JPsi$ itself also contains nonlinear contributions.}

Evaluating Eq.~\eqref{eq:bms} between the initial and final nonradiative states provides the defining relation for gravitational displacement memory,
\begin{equation}
    \Delta h\equiv h(+\infty)-h(-\infty)
    =\Delta\JE+\Delta\JPsi\,.
    \label{eq:memory_offset}
\end{equation}
In particular, a burst of gravitational energy flux generally produces a nonlinear contribution to this offset through $\Delta\JE \neq 0$. The corresponding time-dependent memory rise constitutes a main target for present and future searches of the memory effect~\cite{Grant:2022bla,Inchauspe:2024ibs,Zosso:2026czc,Cogez:2026frh}. However, although its ``source'', $|\dot h|^2$, is non-negative, the null radiation $\JE(u,\vec n)$ contains more than the displacement-memory rise.


\subsection{Memory and Oscillatory Null Radiation}

The origin and properties of the oscillatory null radiation are most transparent in a SWSH decomposition,
\begin{equation}
    h(u,\vec n)=\sum_{\ell\ge2}\sum_{m=-\ell}^{\ell}
    h_{\ell m}(u)\,{}_{-2}Y_{\ell m}(\vec n)\,.
    \label{eq:swsh}
\end{equation}
Inserting Eq.~\eqref{eq:swsh} into Eq.~\eqref{eq:JE}, the null contribution satisfies
\begin{equation}
    \JE^{\ell m}(u)=
    r\sum_{\ell'm',\ell''m''}
    \Gamma^{\ell m}_{\ell'm'\ell''m''}
    \int_{-\infty}^{u}\!\mathrm du'\,
    \dot h_{\ell'm'}\,\overline{\dot h}_{\ell''m''}\,,
    \label{eq:null_couplings}
\end{equation}
with the angular coefficients $\Gamma$ given in Eq.~\eqref{eq:Gamma}. These coefficients obey the selection rule $m=m'-m''$, which reveals the physical origin of the oscillations: the nonaxisymmetric $m\neq0$ null radiation is sourced by interference between different harmonics of the chirping GWs.

\begin{figure}[t]
    \centering
    \includegraphics[width=\columnwidth]{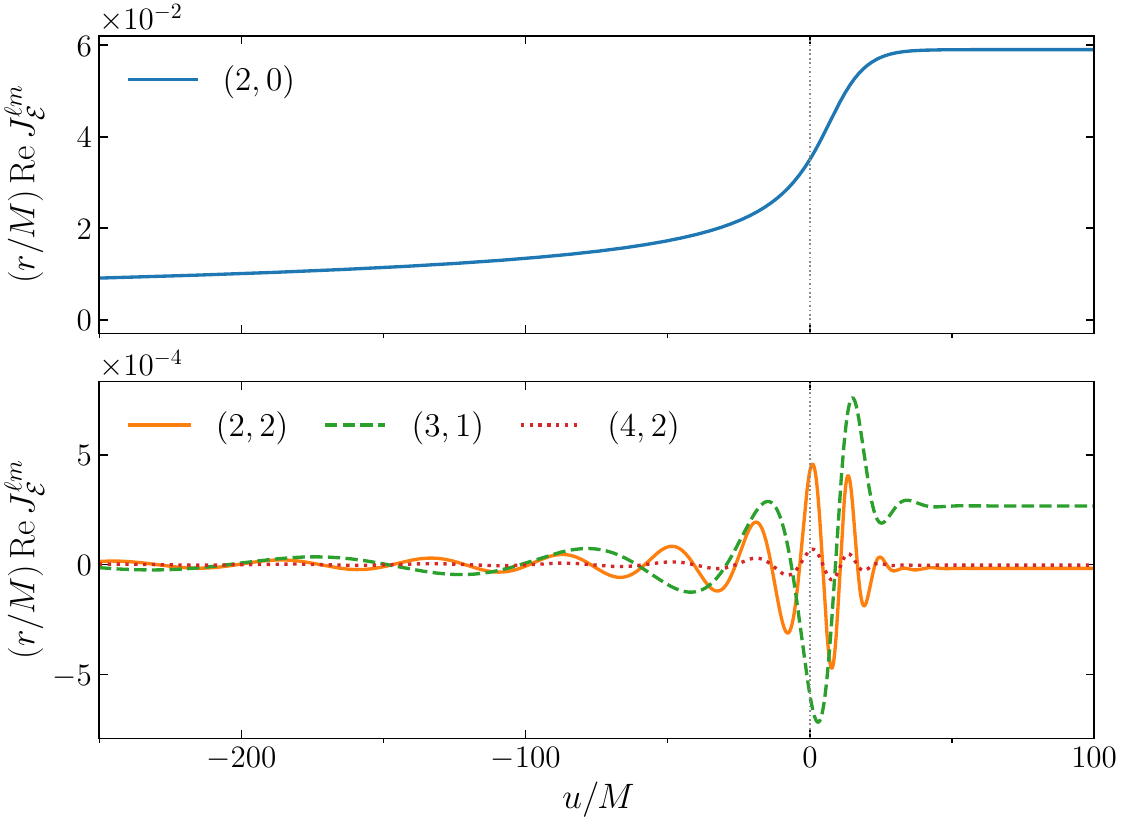}
    \caption{\textbf{Null radiation contains more than memory.} Representative multipoles of the nonlinear null radiation $\JE$, computed through Eq.~\eqref{eq:null_couplings} from the surrogate waveform model \texttt{NRHybSur3dq8\_CCE} for a $q=3$ binary with aligned spins $\chi_{1z}=\chi_{2z}=0.4$. Alongside the dominant displacement-memory mode $(2,0)$ (top), the null radiation exhibits predominantly oscillatory $m\neq0$ modes (bottom), whose amplitudes peak around merger. Note the different vertical scales.}
    \label{fig:modes}
\end{figure}

For simplicity, we restrict ourselves to quasi-circular, nonprecessing binaries, choosing the $xy$-plane of the source frame to coincide with the orbital plane and the $z$-axis to point along the orbital angular momentum, such that $\theta=\iota$ denotes the binary inclination. In this case, the radiation modes approximately follow the orbital phase $\Phi_{\rm orb}$ through $h_{\ell m}\simeq A_{\ell m}(u)e^{-im\Phi_{\rm orb}(u)}$, such that the corresponding flux products in Eq.~\eqref{eq:null_couplings} carry a phase $e^{-im\Phi_{\rm orb}(u)}$. Thus, the $m\neq 0$ null modes themselves chirp at approximately $|m|\Omega_{\rm orb}$, while the $m=0$ terms accumulate secularly, with the $(2,0)$ mode representing the dominant memory contribution\footnote{For nonprecessing binaries, equatorial reflection symmetry further implies that only null modes with even $\ell$ provide a non-zero $m=0$ contribution.}~\cite{Favata:2008yd,Favata:2009ii,Zosso:2026czc} as illustrated in Fig.~\ref{fig:modes}.
This motivates the decomposition of the nonlinear null radiation into its axisymmetric memory and nonaxisymmetric oscillatory contributions,
\begin{align}
    \delta h_{\rm mem}(u,\vec n)
    &\equiv\sum_{\ell\ge2}\JE^{\ell0}(u)\,{}_{-2}Y_{\ell0}(\vec n)\,,
    \label{eq:memory_model}\\
    \delta h_{\rm osc}(u,\vec n)
    &\equiv\sum_{\ell\ge2}\sum_{m\neq0}
    \JE^{\ell m}(u)\,{}_{-2}Y_{\ell m}(\vec n)\,,
    \label{eq:osc_model}
\end{align}
such that $\JE=\delta h_{\rm mem}+\delta h_{\rm osc}$. While this angular decomposition is exact, its interpretation as a separation between the memory rise and oscillatory radiation relies on the particular properties of the quasi-circular, nonprecessing binaries considered here~\cite{Zosso:2026czc,Talbot:2018sgr}.\footnote{It is also worth noting that the $(2,0)$ mode of the complete strain $h=\JE+\JPsi$ also contains an oscillatory ringdown contribution within $\JPsi^{20}$ that must be distinguished from the $(2,0)$ null memory mode $\JE^{20}$~\cite{Mitman:2020bjf,Rossello-Sastre:2024zlr,Albanesi:2024fts}.} In particular, cancellations within the oscillatory flux integrals need not be exact through merger~\cite{Gasparotto:2023fcg}, such that the $m\neq0$ modes may still accumulate small net offsets, as illustrated by the $(3,1)$ mode in Fig.~\ref{fig:modes}. These offsets are, however, observationally negligible compared to the dominant displacement memory. Moreover, note that the split in Eqs.~\eqref{eq:memory_model} and \eqref{eq:osc_model} is defined with respect to the orbital angular momentum axis in the chosen Bondi frame, which provides a natural reference frame for nonprecessing binaries.

Historically, conventional extrapolation-based numerical-relativity waveforms did not naturally capture the nonlinear displacement memory and have been found to approximate the ordinary contribution $\JPsi$~\cite{Mitman:2020bjf}. In contrast, Cauchy--characteristic extraction (CCE) provides direct access to the asymptotic waveform at future null infinity, naturally including the nonlinear memory and the full null radiation sector~\cite{Reisswig:2009rx,Pollney:2010hs,Handmer:2016mls,Mitman:2020pbt}. In the following, we employ the CCE-based surrogate \texttt{NRHybSur3dq8\_CCE}~\cite{Yoo:2023spi}, constructed in a post-Newtonian Bondi frame, to isolate the two contributions in Eqs.~\eqref{eq:memory_model} and \eqref{eq:osc_model} within the fully nonlinear waveform and systematically investigate their observational significance.

\section{Observable Significance of Null Radiation}\label{sec:snr}

Next-generation GW detectors are expected to observe individual high-SNR sources, opening the possibility of a single-event detection of gravitational memory. Particularly promising sources with displacement memory SNRs of up to $50$ are massive black hole binaries observable with LISA~\cite{Inchauspe:2024ibs,Cogez:2026frh}, which are the focus of the following analysis.\footnote{However, the qualitative conclusions of this work are equally relevant to memory searches with other next-generation detectors and to multi-event searches with current data.} Within the quasi-circular, nonprecessing binary parameter space we explore mass ratios $1\leq q=m_1/m_2\leq5$, individual aligned-spin components $|\chi_{iz}|\leq0.7$ and redshifted total masses $M_z=(1+z)(m_1+m_2)$ in the range $10^5\leq M_z/M_\odot\leq10^{7.5}$, as well as the dependence on the inclination $\iota$ and azimuth $\phi$ of the observation direction in the source frame. For concreteness, we consider binaries at redshift $z=1$, adopting the Planck 2018 cosmology~\cite{Planck:2018vyg}. Further details of the numerical setup are given in Appendix~\ref{app:numerics}. 

To assess the observational significance of the two null contributions defined in Eqs.~\eqref{eq:memory_model} and \eqref{eq:osc_model}, we compute their standalone optimal SNR,
\begin{equation}
    \rho_X^2=(\delta h_X|\delta h_X)\,,
    \qquad X\in\{\mathrm{mem},\mathrm{osc}\}\,,
    \label{eq:snr}
\end{equation}
where the noise-weighted inner product is defined as
\begin{equation}
    (a|b)=4\,\mathrm{Re}\int_{f_{\min}}^{f_{\max}}\mathrm df\,
    \frac{\sum_{\lambda=+,\times}\tilde a_\lambda^*(f)\tilde b_\lambda(f)}
    {S_n(f)}\,,
    \label{eq:inner_product}
\end{equation}
employing an analytical sky- and polarization-averaged LISA sensitivity $S_n$~\cite{Robson:2018ifk} and considering the frequency band $10^{-4}$--$10^{-1}\,\mathrm{Hz}$. For reference, the recent Bayesian analysis~\cite{Cogez:2026frh} found that $\rho_{\mathrm{mem}}\gtrsim5$ generally allows for confident gravitational memory detection, while decisive evidence can already be obtained at $\rho_{\mathrm{mem}}\simeq3$.

\begin{figure}[t]
    \centering
    \includegraphics[width=\columnwidth]{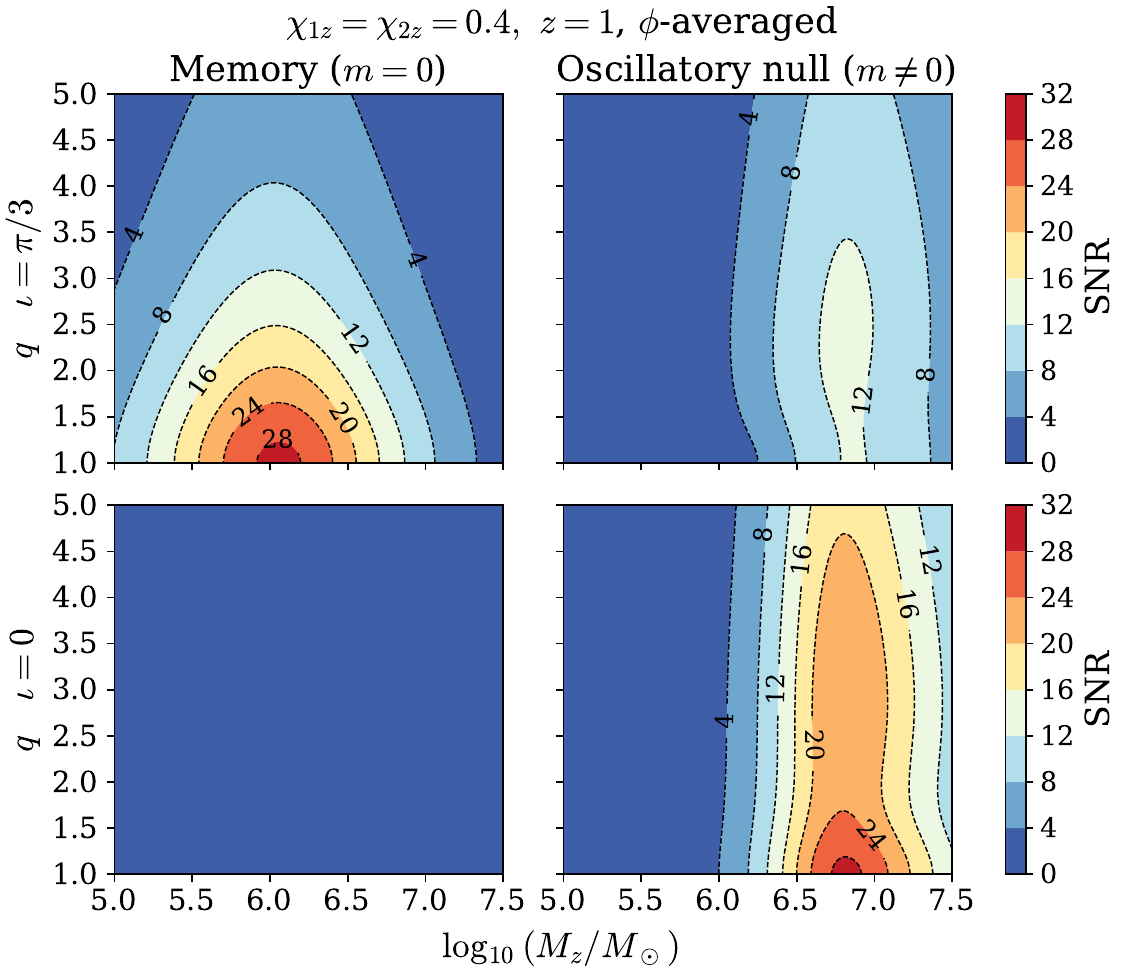}
    \caption{\textbf{Observational significance of null radiation.} SNRs of the memory ($m=0$, left) and oscillatory null radiation ($m\neq0$, right) as functions of redshifted total mass $M_z$ and mass ratio $q$, for inclinations $\iota=\pi/3$ (top) and $\iota=0$ (bottom), at redshift $z=1$ and aligned spins $\chi_{1z}=\chi_{2z}=0.4$. The SNRs are shown as root-mean-square values over the source azimuth $\phi$, as defined in Eq.~\eqref{eq:RMXazimuthalSNR}.}
    \label{fig:waterfall}
\end{figure}

Figure~\ref{fig:waterfall} exemplifies our main claim: oscillatory null radiation constitutes an observationally relevant contribution for binaries favourable to single-event memory detection. The top left panel illustrates that for this choice of parameters the displacement-memory contribution attains appreciable SNRs, with particularly large values towards equal-mass binaries. Remarkably, despite the orders-of-magnitude smaller strain amplitudes of the individual oscillatory null modes (cf.~Fig.~\ref{fig:modes}), their coherent sum attains comparable or even greater SNRs across an extended region of the parameter space. The oscillatory null radiation is particularly pronounced at higher total masses, where its higher-frequency content falls within the sensitive frequency band of LISA, and remains appreciable towards larger mass ratios, where the memory SNR decreases. Nevertheless, the regions of appreciable SNR of both contributions overlap substantially, making them simultaneously relevant for individual sources. For instance, for a binary with $q=3$ and $M_z\simeq3\times10^6M_\odot$ in the upper panels of Fig.~\ref{fig:waterfall}, both contributions attain an SNR of approximately $9.4$.

Most strikingly, the lower panels of Fig.~\ref{fig:waterfall} reveal that for face-on configurations ($\iota=0$), where the displacement-memory offset of the total radiation is negligible, the oscillatory null radiation can attain SNRs comparable to or even greater than those of displacement memory at favourable inclinations. This can be understood from the distinct angular mode content of the two contributions (cf.~Appendix~\ref{app:numerics}). Thus, the very same binary population targeted by displacement-memory searches~\cite{Inchauspe:2024ibs,Cogez:2026frh} also offers prospects for probing nonlinear null radiation in configurations unfavourable to memory detection. In Appendix~\ref{app:numerics}, we extend the analysis to different spin configurations and inclinations, obtaining the same qualitative conclusions. It remains to establish to what extent the oscillatory null radiation constitutes a distinguishable observational signature in its own right, and to what extent its omission from waveform models may instead lead to systematic parameter biases.

\section{Distinguishability of Null Radiation}\label{sec:fisher}

The appreciable SNR of the oscillatory null radiation described in the previous section motivates its inclusion in accurate waveform models, beyond the familiar displacement-memory rise~\cite{Lindblom:2008cm}. While nonlinear radiative corrections, including oscillatory null terms, are also identified within finite-order perturbative descriptions, such as post-Newtonian, post-Minkowskian and perturbative ringdown calculations~\cite{Blanchet:1992br,Blanchet:2023sbv,Blanchet:2023pce,Siddhant:2024nft,Cheung:2022rbm,Mitman:2022qdl}\footnote{In post-Newtonian theory, oscillatory null contributions arising from the hereditary memory integrals are commonly referred to as \emph{oscillatory memory} terms. However, oscillations genuinely do not contribute to the final displacement memory offset.}, the BMS balance laws provide an exact constraint on the full asymptotic radiation. 
This distinguishes null radiation from other nonlinear corrections (cf.~Appendix~\ref{app:proof}), in particular allowing its reconstruction from fully nonlinear numerical-relativity waveforms, including during merger, where the null contributions reach their largest amplitudes.

\begin{figure}[t]
    \centering
    \includegraphics[width=\columnwidth]{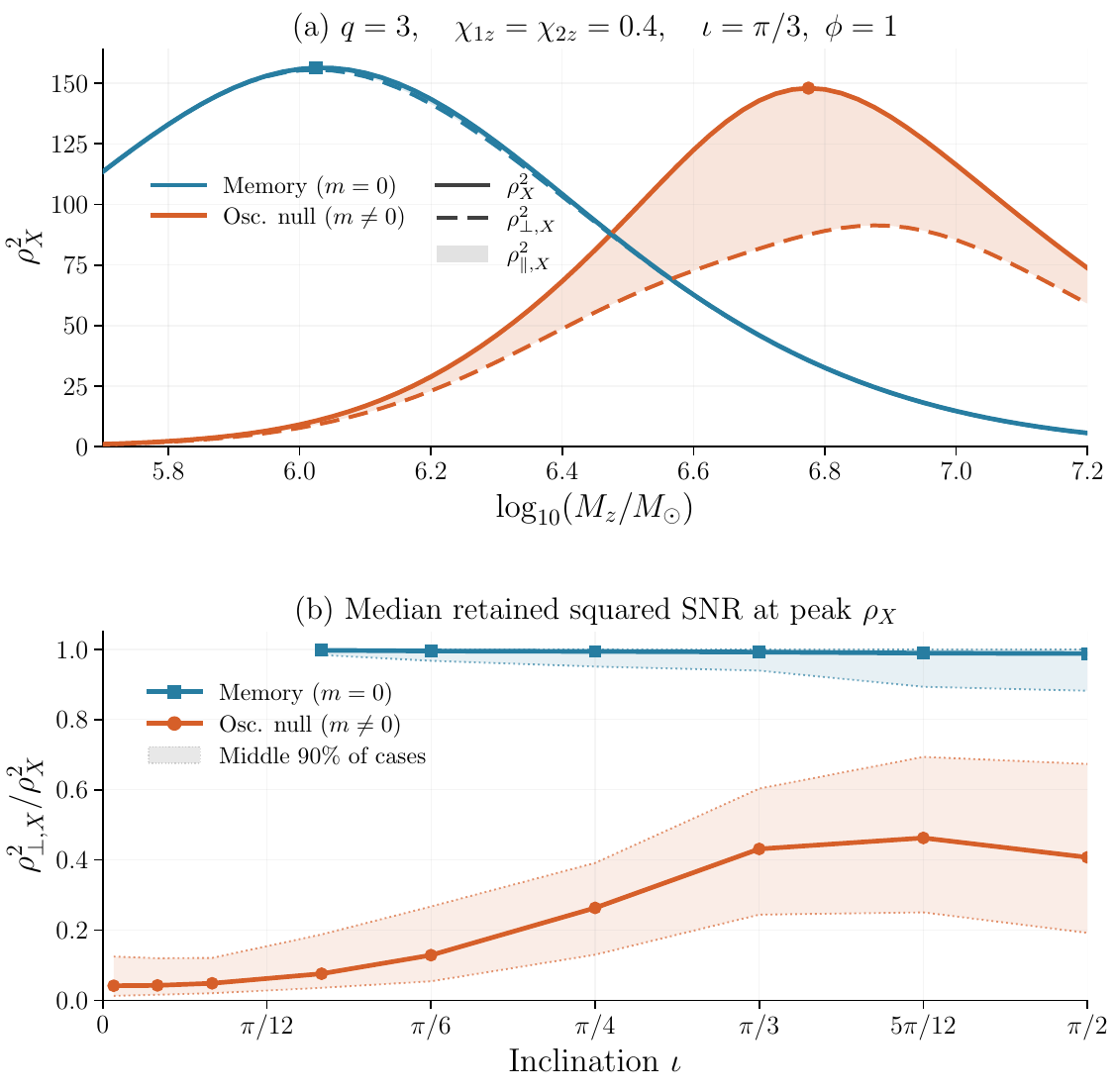}
    \caption{\textbf{Distinguishability of null radiation.} (a) Standalone squared SNR $\rho_X^2$ (solid) and orthogonal squared SNR $\rho_{\perp,X}^2$ (dashed) of the memory ($m=0$) and oscillatory ($m\neq0$) null contributions for $q=3$, $\chi_{1z}=\chi_{2z}=0.4$, $\iota=\pi/3$ and redshift $z=1$. The illustrative choice of azimuth $\phi=1$ yields a standalone oscillatory null SNR close to its azimuth-averaged value in Fig.~\ref{fig:waterfall}. (b) Retained squared-SNR fraction as a function of inclination, evaluated at the mass maximizing the standalone SNR of each contribution. Solid curves correspond to the median, while the shaded bands span the central $90\%$ of eligible cases across the sampled mass ratios, spins and azimuths. Only cases with $\rho_X\geq3$ are included.}
    \label{fig:fisher}
\end{figure}

However, a large standalone SNR does not guarantee that a waveform contribution can be distinguished from variations of the binary parameters. If omitted from a waveform model, part of the contribution may be absorbed through changes in the inferred parameters, while the remaining part leads to a distinguishable waveform residual that drives its individual detectability. We quantify these two effects using a local Fisher projection~\cite{Cutler:2007mi,Vallisneri:2012qq,Seymour:2026bjg}. For either null contribution $\delta h_X$ defined in Eqs.~\eqref{eq:memory_model} and \eqref{eq:osc_model}, we consider the comparison waveform $h_{-X}=h_{\rm CCE}-\delta h_X$ and its parameter derivatives $e_i=\partial_i h_{-X}$. We allow for independent variations of eight waveform parameters,
\begin{equation}
   \boldsymbol{\theta}=(M_z,q,\chi_{1z},\chi_{2z},\iota,\phi,t_c,D_L),
    \label{eq:parameters}
\end{equation}
where $t_c$ denotes the coalescence time and $D_L$ the luminosity distance. In particular, both component spins and the source's distance characterized by the redshift $z$ are allowed to vary independently.

Defining the Fisher matrix $\mathcal F_{ij}=(e_i|e_j)$ and the overlap vector $w_i=(e_i|\delta h_X)$, the squared SNR decomposes into
\begin{equation}
    \rho_X^2=\rho_{\parallel,X}^2+\rho_{\perp,X}^2,
    \qquad
    \rho_{\parallel,X}^2=w_i(\mathcal F^{-1})^{ij}w_j.
    \label{eq:fisher}
\end{equation}
The parallel component can be absorbed through a parameter shift $\delta\theta^i=(\mathcal F^{-1})^{ij}w_j$, whereas the orthogonal component remains. More precisely, the parallel SNR quantifies the magnitude of the systematic parameter displacement in the Fisher metric, $\rho_{\parallel,X}^2=\delta\theta^i\mathcal F_{ij}\delta\theta^j$, and thus provides an upper bound on the bias of any individual parameter relative to its marginalized Fisher uncertainty. By contrast, in the absence of noise, the orthogonal SNR determines the leading loss in maximum log-likelihood upon omitting the contribution, $\Delta\ln\mathcal{L}_{\rm max}\simeq\rho_{\perp,X}^2/2$~\cite{Vallisneri:2012qq}. The two components $\rho_{\parallel,X}$ and $\rho_{\perp,X}$ thus quantify the relevance of the omitted radiation for accurate parameter estimation and for identifying the missing radiation, respectively~\cite{Cutler:2007mi,Vallisneri:2013rc}.

Figure~\ref{fig:fisher} reveals the difference in behaviour of the two null contributions. While for the representative binary in the upper panel both the memory and the oscillatory null contributions attain maximum standalone SNRs of approximately $12$, their orthogonal SNRs differ considerably. The displacement-memory contribution remains predominantly orthogonal to the parameter variations, with a median retained squared-SNR fraction above $98\%$ across all inclinations considered in the lower panel. The reduction in squared memory SNR tends to be larger for anti-aligned spins, although it remains below $5\%$ in $90\%$ of the eligible configurations. The standalone memory SNR thus generally provides a good measure of its detectability, consistent with the findings of the Bayesian analysis in Ref.~\cite{Cogez:2026frh}. 

In contrast, the oscillatory null radiation exhibits a strong dependence on the source configuration. While near face-on only a few percent of its squared SNR typically survive the projection, the median retained fraction reaches approximately $40$--$45\%$ at larger inclinations. Thus, depending on the source configuration, the omission of oscillatory null radiation can lead to systematic parameter biases, distinguishable waveform residuals, or both. Finally, we also verified that the displacement-memory rise and oscillatory null radiation generally constitute distinct observational signatures, even after accounting for binary-parameter degeneracies by computing the normalized overlap of their projected components~\cite{Seymour:2026bjg}. Further details and validation of the local Fisher approximation are given in Appendix~\ref{app:numerics}.

\section{Discussion and conclusion}\label{sec:discussion}

We have shown that in the regime relevant to displacement-memory searches, both the memory and the oscillatory contributions to the nonlinear null radiation must generally be considered. Despite their common origin in the instantaneous asymptotic GW energy flux, the two contributions generally constitute distinguishable observational signatures. The detection of gravitational memory is inherently indirect: frequency-band-limited GW detectors are insensitive to the constant offset itself and can only probe the associated transition. A claim of memory detection therefore requires a time-dependent signal model whose observational significance is directly tied to the defining memory offset~\cite{Zosso:2026czc}. In this context, oscillatory null radiation can considerably enhance the SNR attributed to memory without contributing appreciably to the final nonlinear memory offset. Our results thus motivate two complementary observational strategies:

\begin{center}
\small
\setlength{\tabcolsep}{0pt}
\renewcommand{\arraystretch}{1.15}
\begin{tabular}{@{}p{0.32\columnwidth}@{\hspace{0.04\columnwidth}}p{0.64\columnwidth}@{}}
\toprule
\textbf{I. Displacement memory} & Target the memory rise associated with the defining permanent strain offset.\\[3pt]
\midrule
\textbf{II. Complete null radiation} & Target the full nonlinear null contribution $\JE$, including both memory and oscillatory radiation.\\
\bottomrule
\end{tabular}
\end{center}
While a measurement following strategy II probes the nonlinear energy-flux contribution entering the BMS balance laws, it need not establish the existence of displacement memory. Conversely, it is the measurement of displacement memory itself targeted by strategy I that provides observational access to the connection between the permanent strain offset and supertranslation symmetries of asymptotically flat spacetimes \cite{Strominger:2014pwa}. Our results further support such a dual search strategy: the memory rise, unlike the oscillatory null radiation in many configurations, remains nearly orthogonal to waveform variations in the ordinary radiation, while also exhibiting generally weak mutual degeneracy with the oscillatory null radiation.

However, the identification of the memory rise targeted by strategy I with the $m=0$ null modes adopted in this work relies on the particular properties of quasi-circular, nonprecessing binaries. Extending strategy I to more general sources, in particular eccentric~\cite{Favata:2011qi} and precessing~\cite{Talbot:2018sgr,Rossello-Sastre:2025dep} binaries, requires additional physical input, such as the separation of scales underlying Isaacson averaging proposed in Ref.~\cite{Zosso:2026czc}. Establishing a general and robust model of the observable memory rise from binary coalescences remains a major open task for future claims of memory detection.

Both strategies motivate waveform models that account for the full null radiation. While CCE waveforms naturally contain this contribution, conventional uncorrected extrapolated numerical-relativity waveforms have been found to approximate the ordinary contribution $\JPsi$~\cite{Mitman:2020bjf}. Our results thus provide an observational motivation beyond displacement memory for including the full null-flux correction in waveform models intended to achieve the precision required for memory searches.\footnote{This was recently implemented in the SXS NR catalogue~\cite{Scheel:2025jct}.} This is relevant both to waveform modelling for next-generation detectors and to statistical searches combining current GW observations. For existing waveform model families, it remains to establish to what extent the oscillatory null radiation is already accounted for through perturbative calculations, whereas calibration to uncorrected extrapolated NR waveforms is unlikely to fully capture this contribution around merger. Dedicated studies incorporating the full detector response will be necessary to quantify the resulting systematic parameter biases and to establish the prospects for independently measuring the oscillatory null radiation.

\begin{acknowledgments}
We want to thank Keefe Mitman, David Nichols, Brian Seymour and the LISA memory group for useful discussions. JZ is supported by funding from the Swiss National Science Foundation (Grant No. 242481). The Center of Gravity is a Center of Excellence funded by the Danish National Research Foundation under Grant No. 184. DM is supported by the
Deutsche Forschungsgemeinschaft (DFG, German Research Foundation) under Germany’s Excellence Strategy EXC 2181/1 - 390900948 (the Heidelberg STRUCTURES Excellence Cluster) and the Special Research Fund (Bijzonder Onderzoeksfonds, BOF) of KU Leuven under grant number C16/26/007.
\end{acknowledgments}

\appendix

\section{Definition and angular structure of the null radiation}
\label{app:proof}

In this Appendix we provide mathematical details concerning the null radiation, establishing the uniqueness of its definition, deriving the corresponding mode-coupling coefficients, and commenting on the existence of oscillatory contributions within the null radiation. The following relations hold for general source configurations, unless stated otherwise. 

Following the conventions of Refs.~\cite{Mitman:2020bjf,Zosso:2026czc}, the angular operators entering Eq.~\eqref{eq:JE} are
\begin{equation}
 \K=\frac12\bar\eth^{\,2}\sD^{-1},\qquad
 \sD=\frac18 D^2(D^2+2),
 \label{eq:angular_operators}
\end{equation}
where $D^2$ is the scalar Laplacian on the sphere, $\bar\eth$ is the lowering spin-weight operator, and $\sD^{-1}$ acts only on scalar harmonics with $\ell\ge2$. Writing $\Lambda_\ell=(\ell-1)\ell(\ell+1)(\ell+2)$, their actions on spherical harmonics are
\begin{equation}
 \sD Y_{\ell m}=\frac{\Lambda_\ell}{8}Y_{\ell m},
 \qquad
 \bar\eth^{\,2}Y_{\ell m}=\sqrt{\Lambda_\ell}\,{}_{-2}Y_{\ell m},
 \label{eq:angular_actions}
\end{equation}
such that $\K Y_{\ell m}=4\,{}_{-2}Y_{\ell m}/\sqrt{\Lambda_\ell}$. Consequently, the null-radiation modes are determined by the angular moments of the radiative energy flux,
\begin{equation}
 \dot{J}_{\mathcal E}^{\ell m}(u)=\frac{r}{\sqrt{\Lambda_\ell}}
 \int_{S^2}\!\dd\Omega\,\overline{Y}_{\ell m}|\dot h|^2.
 \label{eq:app_mode}
\end{equation}
Expanding the strain in SWSHs and integrating over retarded time yields Eq.~\eqref{eq:null_couplings}, with the angular coefficients~\cite{Zosso:2026czc,DAmbrosio:2024zok}
\begin{align}
 \Gamma^{\ell m}_{\ell'm'\ell''m''}
 &=\frac1{\sqrt{\Lambda_\ell}}\int_{S^2}\!\dd\Omega\,
 \overline{Y}_{\ell m}\,{}_{-2}Y_{\ell'm'}\,{}_{-2}\overline{Y}_{\ell''m''}\notag\\
 &=(-1)^{m+m''}\sqrt{\frac{(2\ell+1)(2\ell'+1)(2\ell''+1)}{4\pi\Lambda_\ell}}\notag\\
 &\quad\times\threej{\ell'}{\ell''}{\ell}{m'}{-m''}{-m}
 \threej{\ell'}{\ell''}{\ell}{2}{-2}{0}.
 \label{eq:Gamma}
\end{align}
These coefficients obey the selection rules $m=m'-m''$ and $|\ell'-\ell''|\le\ell\le\ell'+\ell''$.

An important general property of $\JE$ follows from the reality of the energy flux. Since $Y_{\ell,-m}=(-1)^m\overline{Y}_{\ell m}$, Eq.~\eqref{eq:app_mode} implies $\JE^{\ell,-m}=(-1)^m\overline{\JE^{\ell m}}$.
Equivalently, the null radiation satisfies
\begin{equation}
 \eth^2\dot\JE=r\mathcal P_{\ell\ge2}|\dot h|^2\in\mathbb R,
 \label{eq:electric_flux}
\end{equation}
where $\mathcal P_{\ell\ge2}$ removes the scalar monopole and dipole contributions. Thus, $\JE$ has purely electric parity, independently of the source dynamics. It is important to note, however, that while the supermomentum balance laws determine the electric-parity part of the strain, Eq.~\eqref{eq:bms} also incorporates the corresponding magnetic-parity constraint through $\JPsi$. The latter thus also contains a magnetic-parity null contribution associated with the angular-momentum flux~\cite{Mitman:2020pbt,Mitman:2020bjf}, which is however not related to displacement memory.

While different definitions of asymptotic supermomentum charges have been proposed~\cite{Mitman:2024uss,Rignon-Bret:2024mef}, the split in Eq.~\eqref{eq:bms} is physically distinguished by the identification of the source of the null radiation with the instantaneous GW energy flux at future null infinity,
\begin{equation}
 \frac{\dd E_{\rm GW}}{\dd u\dd\Omega}
 =\lim_{r\to\infty}\frac{r^2}{16\pi}|\dot h|^2,
 \label{eq:energy_flux}
\end{equation}
which is determined entirely by the asymptotic news, independently of the Coulombic data. This non-negative, quadratic flux accounts for the Bondi energy-momentum loss and constitutes the hard contribution to the supermomentum flux~\cite{Ashtekar:1981,Wald:1999wa,Grant:2021sxk,Maibach:2026wpz}. In particular, it is unchanged by alternative charge prescriptions that absorb the soft contribution into the definition of the charge~\cite{Rignon-Bret:2024mef}. Since the angular inversion is unique on the radiative sector $\ell\ge2$, requiring the null radiation to be sourced by this instantaneous energy flux uniquely fixes $\dot\JE$ in a given Bondi frame, and hence $\JE$ upon fixing its initial value. The BMS balance laws thus identify a distinguished nonlinear contribution within the full asymptotic waveform, without relying on a perturbative expansion of the source dynamics.

Moreover, the same integral structure of the null radiation in Eq.~\eqref{eq:JE} arises independently of the balance laws by solving the asymptotic wave equation sourced by the emitted energy-momentum carried by GWs~\cite{PhysRevD.44.R2945,Thorne:1992sdb,Garfinkle:2022dnm,Heisenberg:2023prj,Heisenberg:2024cjk}.
Indeed, the corresponding TT strain tensor in an asymptotically Minkowskian basis takes the form of the standard nonlinear memory integral~\cite{PhysRevD.44.R2945,Thorne:1992sdb,Favata:2008yd,Talbot:2018sgr,Zosso:2024xgy,Inchauspe:2024ibs}
\begin{equation}
 (J_{\mathcal E})^{TT}_{ij}
 =\frac4r\int_{-\infty}^{u}\!\dd u'\!\int\!\dd\Omega'\,
 \frac{\dd E_{\rm GW}}{\dd u'\dd\Omega'}
 \left[\frac{n'_in'_j}{1-\vec n'\cdot\vec n}\right]^{TT},
 \label{eq:null_tt}
\end{equation}
where the TT projection is taken with respect to $\vec n$. The interpretation of the null radiation as a distinct nonlinear wave-zone contribution sourced by the outgoing GW energy flux is thus also motivated independently of the BMS balance laws.

It is important to note, however, that Eq.~\eqref{eq:null_tt}, or equivalently Eq.~\eqref{eq:JE}, does not generally describe a pure memory rise. Neither the reality nor the non-negativity of the instantaneous energy flux implies monotonic evolution of its individual angular moments. Oscillatory contributions arising from mode interference in Eq.~\eqref{eq:null_couplings} require (i) nonvanishing coupled flux products with oscillatory relative phases and (ii) that their oscillatory contributions do not cancel in the mode sum. As already explained in the main text, for quasi-circular, nonprecessing inspirals, the selection rule $m=m'-m''$ ensures that the leading contributions to a given $m\neq0$ null mode oscillate at approximately the same frequency $|m|\Omega_{\rm orb}$, while their relative amplitudes depend on the binary parameters. Although particular contributions may vanish by symmetry, there is generally no such constraint on the null radiation as a whole. While the identification of the predominantly nonoscillatory contribution with the $m=0$ modes is specific to the orbital-angular-momentum-aligned frame adopted here, its physical motivation lies in the approximate axial symmetry of the orbit-averaged energy flux~\cite{Boyle:2015nqa}.

The presence of such oscillatory contributions on orbital timescales reflects the distinction between the instantaneous GW energy flux at null infinity and its averaged counterpart in the Isaacson description, which accounts for the fundamental limitation that the energy-momentum carried by a wave cannot be localized with a precision better than a few wavelengths~\cite{Isaacson_PhysRev.166.1263,Isaacson_PhysRev.166.1272,maggiore2008gravitational,Heisenberg:2023prj,Zosso:2025ffy}.
For quasi-circular, nonprecessing binaries, this averaging suppresses the oscillatory $m\neq0$ contributions, thereby providing a physical justification for identifying the dominant nonlinear memory with the axisymmetric $m=0$ modes, as well as a basis for generalizing the memory model to arbitrary binaries~\cite{Zosso:2026czc}.

\section{Details and additional results of the numerical analysis}\label{app:numerics}

\begin{figure}[t]
    \centering
    \includegraphics[width=\columnwidth]{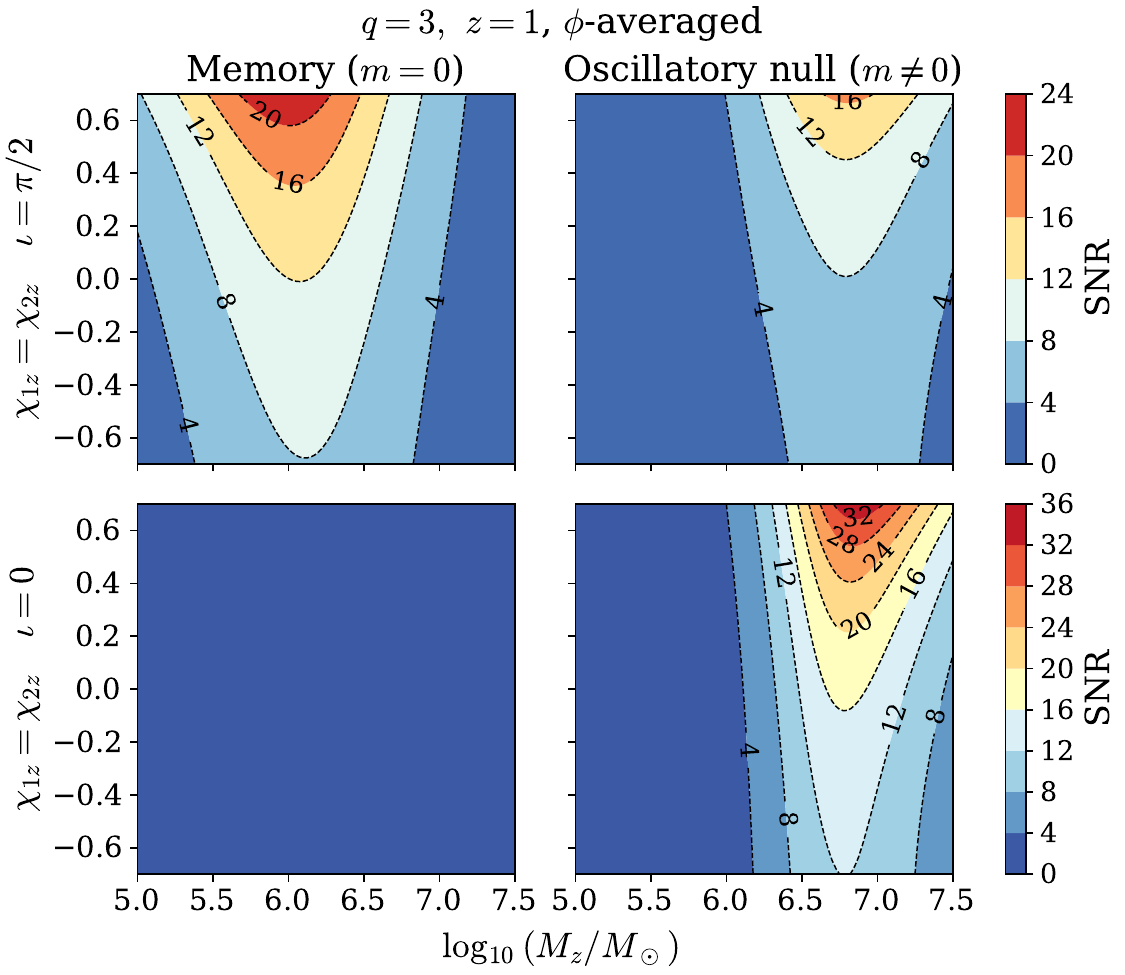}
    \caption{Same as Fig.~\ref{fig:waterfall}, but as functions of equal aligned spins $\chi_{1z}=\chi_{2z}$, for fixed mass ratio $q=3$ and inclinations $\iota=\pi/2$ (top) and $\iota=0$ (bottom).}
    \label{fig:waterfall_spin}
\end{figure}

In this work we studied the SNRs of the null radiation across the parameter range of quasi-circular, nonprecessing binaries specified in Sec.~\ref{sec:snr}. Figure~\ref{fig:waterfall_spin} illustrates the dependence on the component spins. Remarkably, the oscillatory null radiation exhibits a similar enhancement with increasingly aligned spins as the displacement memory. While the oscillatory contribution attains particularly large SNRs face-on, it remains appreciable at inclinations favourable to memory detection, including edge-on configurations ($\iota=\pi/2$). We obtain the same qualitative conclusions for binaries with unequal component spins.

The inclination dependence of the oscillatory null radiation reflects its multipolar content in Eq.~\eqref{eq:null_couplings}. Throughout this work, we reconstruct the nonlinear null radiation $\JE$ from all available strain modes of \texttt{NRHybSur3dq8\_CCE} ($\ell\le5$), retaining all resulting null modes through $\ell=10$.\footnote{The surrogate does not include all subleading strain multipoles, notably the $(3,1)$, $(4,1)$ and $(4,2)$ modes~\cite{Yoo:2023spi}. While their inclusion may refine the quantitative results of our reconstruction and Fisher analysis, we do not expect it to alter the qualitative conclusions of this work.}
Our memory model retains all $m=0$ null modes, including the subleading $\JE^{40}$ contribution. Yet, approximating the memory contribution by its dominant $\JE^{20}$ null mode would change the memory SNR by less than $5.2\%$ in $90\%$ of the sampled configurations with $\rho_{\rm mem}\ge3$, without altering the qualitative conclusions of our analysis. The oscillatory null radiation, on the other hand, is dominated face-on by the $\JE^{22}$ mode, with an appreciable contribution from $\JE^{42}$, while the $\JE^{31}$ modes gain in significance towards edge-on configurations and can even dominate over the $\JE^{22}$ modes. The $\JE^{44}$ modes become particularly relevant for equal-mass, equal-spin binaries, where odd-$m$ modes vanish by symmetry.

\begin{figure}[t]
 \centering
 \includegraphics[width=.95\linewidth]{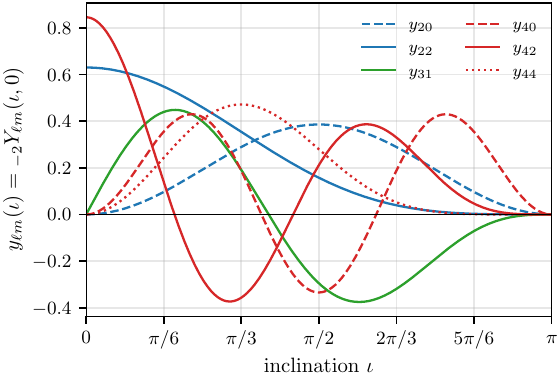}
 \caption{Inclination dependence of selected spin-weight $-2$ spherical harmonics at $\phi=0$.}
 \label{fig:sph_harm}
\end{figure}

The inclination dependence of these contributions can be understood from the angular behaviour of the SWSHs, illustrated in Fig.~\ref{fig:sph_harm}. In particular, at $\iota=0$ only the $m=2$ modes contribute. Moreover, unlike the axisymmetric $m=0$ memory contribution, the oscillatory null radiation exhibits a $\phi$-dependent SNR due to interference between different $m$ sectors. This dependence becomes particularly pronounced towards edge-on configurations, where additional modes, notably $\JE^{3\pm1}$, gain in relative significance. To account for this azimuthal dependence within the SNR sweeps, we therefore display the root-mean-square SNR
\begin{equation}\label{eq:RMXazimuthalSNR}
    \bar\rho_X=\sqrt{\langle\rho_X^2\rangle_\phi}
    =\left[\frac{1}{2\pi}\int_0^{2\pi}\!\dd\phi\,\rho_X^2(\phi)\right]^{1/2},
\end{equation}
accounting for the coherent interference at each azimuth before averaging. For the distinguishability analysis in Sec.~\ref{sec:fisher}, we instead explicitly sample individual azimuths. In this case, the azimuthal origin of the source frame is fixed by requiring $h_{22}$ to be real and positive at $u=-25M$, using an odd-$m$ mode to resolve the remaining $\pi$ ambiguity when applicable.

To assess the mutual distinguishability of the memory and oscillatory null contributions, we project both onto the orthogonal complement of the eight-dimensional parameter tangent space of the ordinary contribution $\JPsi=h_{\rm CCE}-\JE$. Denoting the corresponding projector by $P_\perp$, we define their normalized overlap
\begin{equation}
    \mathcal O^\perp=
    \frac{(P_\perp\delta h_{\rm mem}|P_\perp\delta h_{\rm osc})}
    {\|P_\perp\delta h_{\rm mem}\|\,\|P_\perp\delta h_{\rm osc}\|}.
    \label{eq:projected_overlap}
\end{equation}
Following the geometric interpretation of Ref.~\cite{Seymour:2026bjg}, allowing the amplitude of either contribution to vary independently then reduces the projected squared SNR of the other by a fraction $|\mathcal O^\perp|^2$. Among the sampled configurations with both standalone SNRs $\ge3$ and both projected SNRs $\ge0.5$, this additional reduction is below $1\%$ in half of the cases and below approximately $10\%$ in $90\%$ of the cases. Larger degeneracies occur in particular configurations, reaching up to $68\%$ for an edge-on binary with $q=2$, $\phi=3\pi/2$ and $(\chi_{1z},\chi_{2z})=(-0.7,0)$. Nevertheless, the two contributions generally remain weakly degenerate, further supporting the distinction between the two observational strategies proposed in Sec.~\ref{sec:discussion}.

The parameter range explored in this work lies within the training region of the CCE-based surrogate \texttt{NRHybSur3dq8\_CCE}, which has been shown to accurately reproduce numerical-relativity waveforms~\cite{Yoo:2023spi}. Since the null radiation is reconstructed from the well-resolved primary radiation through the exact BMS balance laws, we expect its dominant multipoles to be reliably determined. Future work should, however, quantify their accuracy for precision measurements with LISA.
The Fisher analysis samples 70 intrinsic binary configurations, nine inclinations, 12 equally spaced azimuths and 101 logarithmically spaced redshifted masses, with all statistics referring to this grid without astrophysical population weighting.
We assess the validity of the Fisher approximation~\cite{Vallisneri:2007ev} by evaluating the waveform residuals at the predicted parameter shifts. While these shifts can become inaccurate in strongly degenerate configurations, particularly near face-on, nonlinear refits of representative binaries reproduce the predicted residual SNRs to within $1\%$. Furthermore, varying the time resolution, multipolar truncation, waveform duration and finite-difference steps yields changes below $0.4\%$ in the SNRs and below $0.4$ percentage points in the retained squared-SNR fractions in our convergence tests. Throughout this work, we evaluate the SNRs over $-2500\le u/M\le130$ with a time step of $0.125M$, using the Fourier transforms of the tapered news.

\bibliographystyle{utcaps}
\bibliography{references}
\end{document}